\documentclass[aps,prx,superscriptaddress,twocolumn,nofootinbib,nobibnotes,floatfix,showpacs,reprint,longbibliography]{revtex4-2}
\usepackage{siunitx}
\usepackage[utf8]{inputenc}
\usepackage{orcidlink}
\usepackage{amsmath,amsfonts,amssymb}
\usepackage{color}
\usepackage{soul} 
\usepackage{subfigure}
\usepackage{multirow}
\usepackage{dcolumn} 
\usepackage{bm} 
\usepackage{graphicx} 
\usepackage{hyperref} 
\hypersetup{
    colorlinks={true},
    linkcolor={blue},
    citecolor={blue},
    urlcolor={blue}
}

\usepackage{xcolor}         
\usepackage{ulem}

\newcommand{\lt}{\left}
\newcommand{\rt}{\right}
\newcommand{\lb}{\left\lbrace}
\newcommand{\rb}{\right\rbrace}

\newcommand{\nn}{\nonumber}

\newcommand{\mc}{\mathcal}

\newcommand{\wtd}{\widetilde}

\newcommand{\bk}{\boldsymbol{k}}

\begin{document}

\title{Altermagnetic Spin Splitting and Anomalous Hall Responses \\in Rare-Earth hexagonal antimonides}

\author{Chanchal K. Barman}
\email{arckb2@gmail.com}
\affiliation{Dipartimento di Fisica, Universit\`a di Cagliari, Cittadella Universitaria, Monserrato (CA) 09042, Italy}
\affiliation{Institute of Physics, Polish Academy of Sciences, Aleja Lotnik\'ow 32/46, 02668 Warsaw, Poland}
\author{Alessio Filippetti}
\affiliation{Dipartimento di Fisica, Universit\`a di Cagliari, Cittadella Universitaria, Monserrato (CA) 09042, Italy}
\affiliation{CNR - Istituto Officina dei Materiali (IOM), Cittadella Universitaria, Monserrato, (Ca) 09042, Italy}
\author{Fabio Bernardini}
\affiliation{Dipartimento di Fisica, Universit\`a di Cagliari, Cittadella Universitaria, Monserrato (CA) 09042, Italy}

\begin{abstract}
We propose the little explored class of hexagonal rare-earth antimonides as potentially viable materials for efficient spintronic and spin-orbitronic implementations. Taking antiferromagnetic GdPdSb as a reference, we show by ab-initio calculations and symmetry analysis that the peculiar structural and magnetic properties of these systems are directly reflected into altermagnetic electronic structure and intrinsic Hall responses.
Specifically, the nonrelativistic magnetic structure displays a robust altermagnetic spin splitting which firmly persists even in the presence of spin-orbit coupling. Furthermore, relativistic magnetic symmetry allows finite anomalous Hall and spin anomalous Hall conductivities generated by uncompensated Berry and spin-Berry curvatures, respectively.
These results establish GdPdSb as a promising material prototype where robust altermagnetism and intrinsic spin-current conversion mechanisms can be actually achieved and exploited in devices.
\end{abstract}

\date{\today}
\maketitle
\section{Introduction}
In recent years, there has been growing interest in harnessing internal quantum degrees of freedom of electron—such as charge, spin, and orbital angular momentum—for advancing electronic transport technologies \cite{Spintronics2001,Spintronics2004,SHE2015,AHE2010,Colloquium2023,OHE2023Ti}. Among the key phenomena enabling such control are the anomalous Hall effect (AHE)\cite{Colloquium2023,AHE2010} and the spin Hall effect (SHE)\cite{SHE2015}, which produce transverse charge and spin currents, respectively, in response to an applied electric field. These anomalous responses at intrinsic level, originate from the quantum geometry of electronic Bloch states, and could drive the development of energy-efficient, high-speed spintronic devices.

The traditional binary classification of magnetic materials into FMs and AFMs has been fundamentally broadened by the recent discovery of altermagnets (AMs)--a newly identified class of magnetic materials that exhibit symmetry-protected spin-split bands, akin to FMs, while preserving zero net magnetization, as in AFMs\cite{AM2022PRX,SmejkalAM2022beyondFM,Zunger2020NRS,Igor2022Editorial,krempasky2024altermagnetic,jiang2025metallic,MnTe2024Lee,RuO2ScAd2024}. 
Altermagnetism originates from specific spin-space group symmetries that break time-reversal symmetry ($\mc{T}$) while preserving certain spatial crystal symmetries. This results in a spin-split electronic band structure without any macroscopic magnetization\cite{AM2022PRX,SmejkalAM2022beyondFM,CrSb2024AM}. Unlike conventional collinear AFMs, which retain the combined symmetry of $\mathcal{T}$ and spatial translation or inversion--resulting in spin-degenerate bands--altermagnets lack this composite symmetry, enabling a finite anomalous Hall effect (AHE) even in the absence of a net magnetic moment \cite{Smejkal2020AM-AHE,feng2022anomalous,reichlova2024observation}. The presence of nontrivial Berry curvature and spin–orbit coupling in such systems opens a new frontier for magnetic and transport phenomena--combining the advantages of both FMs and AFMs. Consequently, altermagnets are rapidly gaining traction as versatile platforms for next-generation spintronic and orbitronic technologies\cite{song2025altermagnets,bai2024altermagnetism,Zarzuela2025transport}.

Amidst this evolving landscape, very little attention was given, so far, to the RPdSb (R = rare-earth) family of ternary compounds. Earlier studies~\cite{gupta2015review}, show that several members of this family crystallize in hexagonal P6$_3$/mmc structure \cite{malik1991magnetic,gupta2015review}, and contain localized rare-earth $4f$ moments. In particular, A-type antiferromagnetic ordering is found in GdPdSb, with ordering temperatures in the range $T_N\sim 13$--$17$ K~\cite{malik1991magnetic,Casper2007}. The A-type order, made of in-plane aligned Gd magnetic moments antiferromagnetically compensated between neighboring planes~\cite{Casper2007} suggests that GdPdSb could be a possible candidate for the search of altermagnetic spin splitting and intrinsic Hall responses. However, Berry-curvature and anomalous Hall responses remained completely unexplored in this material or any other compound of this family, so far.

In this work, we focus on GdPdSb as a representative member of the RPdSb family. We first show, using nonrelativistic spin-group symmetry analysis and first-principles calculations, that A-type antiferromagnetic GdPdSb satisfies the symmetry requirements for altermagnetic spin splitting. We then include spin--orbit coupling and show that the altermagnetic splitting largely survives, confirming its nonrelativistic origin. Finally,
we analyze the symmetry-allowed intrinsic anomalous Hall and spin anomalous Hall conductivities of the spin--orbit-coupled magnetic phase, \textcolor{black}{which originate from the Berry curvature and spin Berry curvature of the
electronic bands, respectively}. Our results establish GdPdSb as a rare-earth altermagnetic material in which nonrelativistic altermagnetic spin splitting coexists with relativistic Hall and spin-current responses.

\begin{figure*}[tb!]
\centering
\includegraphics[width=\linewidth]{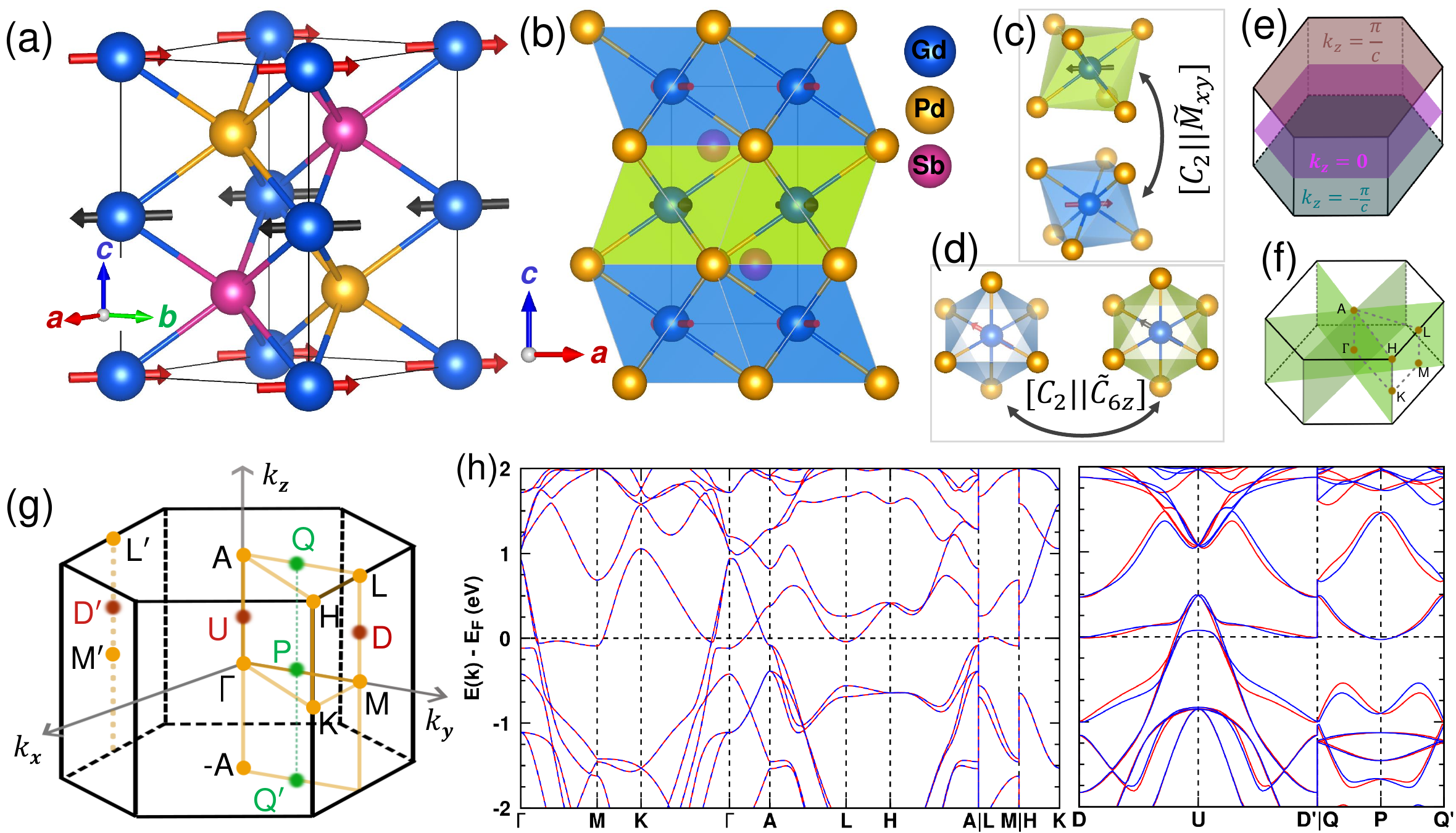}
\caption{(Color online) Crystal structure and electronic properties of RPdSb. (a) Magnetic moment orientations on the R atoms, indicated by red and black arrows. (b) Same as (a), shown with the R--Pd octahedral arrangement. (c) $\lt[C_2\vert\vert \wtd{M}_{xy}\rt]$-symmetry operations connecting the opposite-spin sublattices in R--Pd octahedra. (d) Same as (c) but for spin-group  operation $[C_2\vert\vert \wtd{C}_{6z}]$. (e-f) Nodal surfaces in the BZ where spin-degenerate band dispersions are protected by spin-group symmetries as discussed in the texts. (g) Three-dimensional BZ with high-symmetry and off–high-symmetry points. The representative fractional coordinates of the off-high-symmetry points
are listed in Ref.~\cite{offhs_points_note}. (h) Electronic band structure of GdPdSb in the absence of spin–orbit coupling (SOC). Spin-up and spin-down bands are shown as red and blue lines, respectively.} 
\label{fig:crystal}
\end{figure*}

\section{Results and Discussion}

\subsection{Crystal Structure and Symmetry}

The hexagonal crystal structure of ternary RPdSb is illustrated in Fig.~\ref{fig:crystal}(a). We consider an antiferromagnetic
configuration in which the Gd moments are ferromagnetically aligned within the basal plane and antiferromagnetically stacked along the crystallographic $c$ direction \cite{Casper2007}. Such a spin arrangement is known as A-type antiferromagnetic (A-AFM) ordering. The ordered moments are chosen along the in-plane $[1\bar{1}00]$ direction. \textcolor{black}{ This choice fixes a representative in-plane N\'eel-vector orientation for the relativistic calculations. We verified that choosing the N\'eel vector
along other in-plane Cartesian directions, such as the $x$ or $y$ axis, does not significantly change the magnetic ground state energy. Similar in-plane N\'eel-vector configurations are also reported in hexagonal altermagnetic systems such as MnTe~\cite{amin2024nanoscale,MnTe2024Hariki}.}
In this structure, the magnetic rare-earth (R) atoms occupy the $2a (0, 0, 0)$ Wyckoff position, while the nonmagnetic Pd and Sb atoms reside at the $2d (1/3, 2/3, 3/4)$ and $2c (1/3, 2/3, 1/4)$ positions, respectively. Each rare-earth atom is surrounded by six Pd or Sb atoms, forming R--Pd and R--Sb octahedra (see Fig.\,\ref{fig:crystal}(b)), and the magnetic R atoms form two distinct sublattices with opposite spin orientations. The nonmagnetic crystal structure of RPdSb belongs to the centrosymmetric space group $P6_3/mmc$ with point group $6/mmm$ (D$_{6h}$), which contains a total of 24 symmetry operations \cite{bilbao1,bilbao2,bilbao3}.
\textcolor{black}{The same-spin sublattice transformations within this magnetic structure
define a centrosymmetric halving subgroup $H=D_{3d}$, which is isomorphic to the site-symmetry group of the $2a (0,0,0)$ Wyckoff position. The opposite-spin sublattices are connected by the remaining coset operations.
These include the sixfold screw rotation about the $z$ axis, $\wtd{C}_{6z}=\lb C_{6z}\vert 0,0,1/2 \rb$, together with $\wtd{C}_{2z}=\lb C_{2z}\vert 0,0,1/2 \rb$ and $\wtd{C}_{2y}=\lb C_{2y}\vert 0,0,1/2 \rb$. In addition, the relevant mirror-type operations in the coset are $\wtd{M}_{xy}=\lb M_z\vert 0,0,1/2 \rb$ and
$\wtd{M}_{xz}=\lb M_y\vert 0,0,1/2 \rb$. Here, $\wtd{M}_{xy}$ should be understood as a horizontal mirror operation, since it acts as
$(x,y,z)\rightarrow(x,y,-z+1/2)$. Therefore, although it contains a $c/2$ translational part in Seitz notation, it is not a conventional glide
plane because the translation is perpendicular to the mirror plane.  In contrast, $\wtd{M}_{xz}$ is a vertical $c$-glide operation, since the $c/2$ translation lies within the $xz$ mirror plane. For these definitions, the crystallographic $a$ and $c$ axes are mapped to the Cartesian $x$ and $z$ directions, respectively.}

\subsection{Electronic structure and altermagnetic spin splitting}

The collinear antiferromagnetic order in RPdSb can be naturally described within the framework of nonrelativistic spin groups \cite{AM2022PRX,SmejkalAM2022beyondFM,Zunger2020NRS}, which account for the distinct transformations in spin and real space. In this formalism, crystal symmetry operations are expressed as composite transformations
$\lt[ R^s\vert\vert R^r \rt]$, where $R^s$ acts solely on the spin degrees of freedom, while $R^r$ acts in real space, including both atomic positions and crystal momentum. In the nonrelativistic limit, spin is a good quantum number, and the band energies can be written as $\varepsilon_n(s,\bk)$, where $s$ labels the spin sector.

\begin{figure*}[htb!]
\centering
 \includegraphics[width=\linewidth]{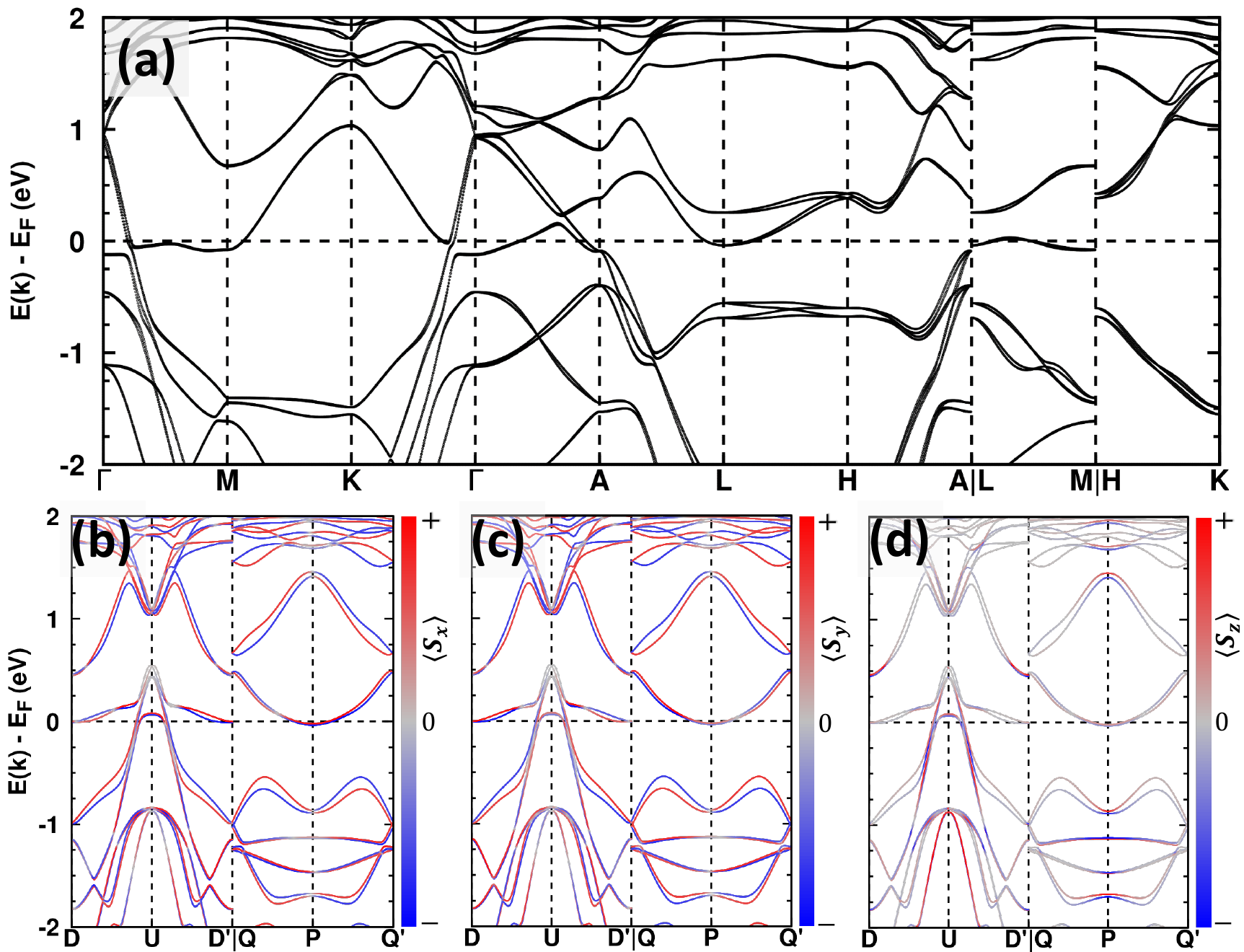}
\caption{SOC-coupled band structure and spin texture of A-type antiferromagnetic GdPdSb. (a) Relativistic band structure along the high-symmetry and off--high-symmetry momentum path. The altermagnetic spin splitting survives along the off--high-symmetry segments D-U-D$'$ and Q-P-Q$'$ \cite{offhs_points_note} after SOC is included. (b--d) Enlarged band structure along the off--high-symmetry path, with the color scale representing the band-resolved spin expectation values $\langle S_x\rangle$, $\langle S_y\rangle$, and $\langle S_z\rangle$, respectively. The spin texture is dominated by in-plane components, while $\langle S_z\rangle$ remains comparatively small. The persistence of the spin-split branches after SOC confirms that the dominant splitting is altermagnetic exchange-driven rather than SOC-driven.}
\label{fig:socband}
\end{figure*}

For A-type antiferromagnetic RPdSb, the two magnetic sublattices, distinguished by the opposite spin orientations of the rare-earth atoms,
are not connected by inversion or by a primitive lattice translation, as in conventional collinear antiferromagnets. Instead, they are related through combined operations of a twofold spin-space rotation and a corresponding real-space operation, denoted by $\lt[C_2\vert\vert R^r \rt]$. Here $C_2$ represents a twofold rotation of the spin moment about an axis perpendicular to the spin quantization axis, while $R^r$ is a crystal operation acting on the real-space lattice and on momentum space. In conventional collinear antiferromagnets, $R^r$ is inversion $\bar{E}$ or a lattice translation $t$. In such cases, the two opposite-spin sectors are related at the same momentum, leading to spin-degenerate bands throughout the Brillouin zone. By contrast, in RPdSb the opposite-spin sublattices are connected by nontrivial real-space operations such as glide mirrors and screw rotations, as illustrated for the R--Pd octahedral environment in Fig.~\ref{fig:crystal}(c,d).

The action of an opposite-spin operation on the band energy can be written as
\begin{equation}
\lt[ C_2\vert\vert R^r \rt]\varepsilon_n(s,\bk)
=
\varepsilon_n(-s,R^r\bk),
\end{equation}
and if the electronic energy is invariant under this operation, then it must be:
\begin{equation}
\varepsilon_n(s,\bk)
=
\varepsilon_n(-s,R^r\bk).
\label{eq:spin_group_relation}
\end{equation}
Equation~\eqref{eq:spin_group_relation} relates opposite-spin bands at symmetry-connected momenta $\bk$ and $R^r\bk$. A spin degeneracy at the same momentum is obtained only when $\bk$ is invariant under the corresponding real-space operation, up to a reciprocal lattice vector,
\begin{equation}
R^r\bk=\bk+\mathbf{G}.
\label{eq:invariant_condition}
\end{equation}
Thus, spin degeneracy is protected only on selected invariant planes, lines, or points of the Brillouin zone, whereas any other generic momenta are allowed to be spin split.

For the hexagonal parent structure of RPdSb, the relevant opposite-spin operations include the horizontal glide $\wtd{M}_{xy}$, the vertical glide $\wtd{M}_{xz}$, and the screw rotations $\wtd{C}_{6z}$, $\wtd{C}_{2z}$, and $\wtd{C}_{2y}$ \cite{bilbao1,bilbao2,bilbao3}. The nonsymmorphic translational parts of these operations connect the opposite-spin rare-earth sublattices in real space, while their point parts determine the momentum mapping. In the Cartesian convention used here, the corresponding momentum transformations are
%
\begin{eqnarray}
\bk' = R^r\bk =
\begin{cases}
\lt(k_x,k_y,-k_z\rt), &
R^r=\wtd{M}_{xy}, \\[2pt]
\lt(k_x,-k_y,k_z\rt), &
R^r=\wtd{M}_{xz}, \\[2pt]
\lt(\frac{k_x}{2}-\frac{\sqrt{3}k_y}{2},
\frac{\sqrt{3}k_x}{2}+\frac{k_y}{2},k_z\rt), &
R^r=\wtd{C}_{6z}, \\[6pt]
\lt(-k_x,-k_y,k_z\rt), &
R^r=\wtd{C}_{2z}, \\[2pt]
\lt(-k_x,k_y,-k_z\rt), &
R^r=\wtd{C}_{2y}.
\end{cases}\nn\\
\label{eq:spinsplit}
\end{eqnarray}
%

For example, the operation $\lt[ C_2\vert\vert \wtd{M}_{xy}\rt]$ relates the band energies as
\begin{equation}
\varepsilon_n(s,\bk)
=
\varepsilon_n(-s,\wtd{M}_{xy}\bk),
\end{equation}
where the point part of $\wtd{M}_{xy}$ acts as
\begin{equation}
M_z\bk
=
M_z(k_x,k_y,k_z)
=
(k_x,k_y,-k_z).
\end{equation}
Therefore, on the invariant planes $k_z=0$ and $k_z=\pm\pi/c$, where $M_z\bk=\bk+\mathbf{G}$, the two opposite-spin sectors become degenerate,
\begin{equation}
\varepsilon_n(s,\bk)=\varepsilon_n(-s,\bk).
\end{equation}
Similarly, the vertical glide $\wtd{M}_{xz}$ protects degeneracy on the corresponding vertical invariant plane, including the $\Gamma$--K--H--A plane shown in Fig.~\ref{fig:crystal}. The spin-degenerate planes associated with these symmetries are highlighted in colored planes in the BZ shown in Fig.\,\ref{fig:crystal}(e-f).
The sixfold screw operation $\wtd{C}_{6z}$ gives $\varepsilon_n(s,\bk) = \varepsilon_n(-s,C_{6z}\bk)$ with   $C_{6z} \bk = C_{6z}(k_x,k_y,k_z)=(k_x/2-\sqrt{3}k_y/2 ,\sqrt{3}k_x/2 + k_y/2, k_z)$. This operation relates opposite-spin bands at momenta connected by the sixfold rotation. However, it does not by itself imply spin degeneracy at every point of the rotationally related momentum sectors. Same-$\bk$ spin degeneracy follows only when the momentum satisfies the invariance condition in Eq.~\eqref{eq:invariant_condition}, or equivalently when the little co-group of $\bk$ contains an appropriate opposite-spin operation.
The twofold screw rotations $\wtd{C}_{2z}$ and $\wtd{C}_{2y}$ also protect degeneracies along high-symmetry lines that remain invariant under these operations following the relationship given in Eq.~\eqref{eq:spinsplit}.
Therefore, the full set of opposite-spin operations $\wtd{M}_{xy}$, $\wtd{M}_{xz}$, $\wtd{C}_{6z}$, $\wtd{C}_{2z}$, and $\wtd{C}_{2y}$ determines the nodal structure of the nonrelativistic spin-polarized bands. High-symmetry points, lines, and planes whose little co-groups contain at least one of these operations remain spin-degenerate. In contrast, generic momenta away from these invariant subspaces are not left invariant by any $\lt[ C_2\vert\vert R^r\rt]$ operation, and the spin degeneracy is lifted. This symmetry-enforced separation between spin-degenerate high-symmetry regions and spin-split generic momenta is the characteristic altermagnetic band structure. 
\textcolor{black}{In Fig.~\ref{fig:crystal}(c,d), the opposite-spin transformations are illustrated using the R--Pd octahedral environment for clarity. An equivalent transformation pattern is obtained for the R--Sb octahedra, since the same rare-earth sublattices and spin-group operations are
involved.}

To examine the spin splitting away from the high-symmetry directions and planes, we calculate the electronic band structure of GdPdSb along the off-high-symmetry paths D-U-D$'$ and Q-P-Q$'$~\cite{offhs_points_note}, highlighted in Fig.\,\ref{fig:crystal}(g). 
The resulting band structure, computed in absence of spin–orbit coupling (SOC), is shown in Fig.\,\ref{fig:crystal}(h). As expected from the symmetry analysis, the bands remain spin-degenerate along all high-symmetry directions, while along the off–high-symmetry directions D-U-D$'$ and Q-P-Q$'$ the spin degeneracy is lifted. The spin-up and spin-down bands are indicated by red and blue lines, respectively. Notably, along D-U direction the largest spin splitting of around 140 meV was found at around 0.6 eV below the E$_F$ level. This confirms that A-type GdPdSb realizes a nonrelativistic altermagnetic spin-split band structure. We further note that the Wyckoff-position and symmetry configuration of the rare-earth atom in GdPdSb are consistent with the altermagnetic criteria formulated in a recent manuscript~\cite{AFiM2025}, where altermagnetism is inferred from the site-symmetry group of the Wyckoff positions occupied by magnetic atoms. This result is also consistent with recent spin-group analysis of related hexagonal rare-earth ternary antiferromagnets~\cite{CKB2024AMEuAuSb}, suggesting that A-type antiferromagnetic order in this structural family provides a general route to altermagnetic spin splitting.

\noindent Upon inclusion of SOC, spin ($s$) is no longer a good quantum number, and the nonrelativistic spin-group formalism ceases to be applicable. In this relativistic regime, the symmetry analysis must instead be carried out within the framework of magnetic space groups. Consequently, the composite spin-group operations $\lt[ R^s\vert\vert R^r \rt]$ are replaced by magnetic symmetry operations of the form $\lt[ R\vert\vert R \rt]$, where the same transformation $R$ acts simultaneously on both the spin and real-space degrees of freedom. As a result, the spin degeneracies protected in the nonrelativistic case are generally lifted, giving rise to a qualitatively different band topology. For the chosen in-plane N\'eel-vector orientation, where the Gd moments
are aligned along $[1\bar{1}00]$, the inclusion of SOC lowers the symmetry
to the monoclinic magnetic space group (MSG) $P2_1/m.1$ in BNS notation
(No.~11.50)~\cite{Stokes:zm5027}. In this relativistic setting, though spin is not an exact quantum number, the band-resolved spin expectation value remains a useful diagnostic tool for identifying the spin character of the split bands. Figure~\ref{fig:socband} shows the SOC-coupled band structure of GdPdSb along the same high-symmetry and off--high-symmetry momentum path used in the nonrelativistic analysis. The most important observation is that the characteristic altermagnetic splitting along the off--high-symmetry segments D-U-D$'$ and Q-P-Q$'$ survives after SOC is included. This demonstrates that the splitting is not generated by relativistic SOC, but is instead rooted in the exchange-split altermagnetic band structure. SOC mainly produces avoided crossings, spin mixing, and a redistribution of Berry curvature near band anticrossings, which are essential for the Hall response discussed below.

To visualize the spin character of the SOC-coupled bands, we evaluate
\begin{equation*}
\langle S_\alpha \rangle
= \langle u_{n\bk} | \hat{S}_\alpha | u_{n\bk} \rangle,
\qquad \alpha=x,y,z,
\end{equation*}

where $|u_{n\bk}\rangle$ is the cell-periodic part of the Bloch spinor eigenstate. As shown in Fig.~\ref{fig:socband}(b--d), the spin texture of the split bands is dominated by the in-plane spin component, consistent with the direction of the ordered Gd moments. In contrast, $\langle S_z\rangle$ remains comparatively small over the spin-split bands close to the Fermi level. The opposite branches of the altermagnetically split bands carry opposite spin expectation values, confirming that the SOC-coupled bands retain the spin-alternating character inherited from the nonrelativistic altermagnetic state. It is useful to emphasize that even after the inclusion of SOC, the altermagnetic spin splitting remains clearly visible in the band structure. Thus, the leading splitting originates from the exchange-driven altermagnetic band structure, while SOC acts primarily as a perturbation that mixes spin and orbital character and generates Berry curvature and spin Berry curvature. This mechanism plays a key role in determining the transport properties of GdPdSb. The altermagnetic exchange field generates a pronounced momentum-dependent spin splitting, while spin–orbit coupling enables the emergence of finite anomalous Hall and spin anomalous Hall responses by inducing Berry curvature hotspots in the electronic structure. Consequently, the SOC-coupled  electronic structure provides the bridge between the nonrelativistic altermagnetic band splitting and the relativistic Hall responses analyzed in the following section.

\begin{figure}[htb!]
\centering
\includegraphics[width=\linewidth]{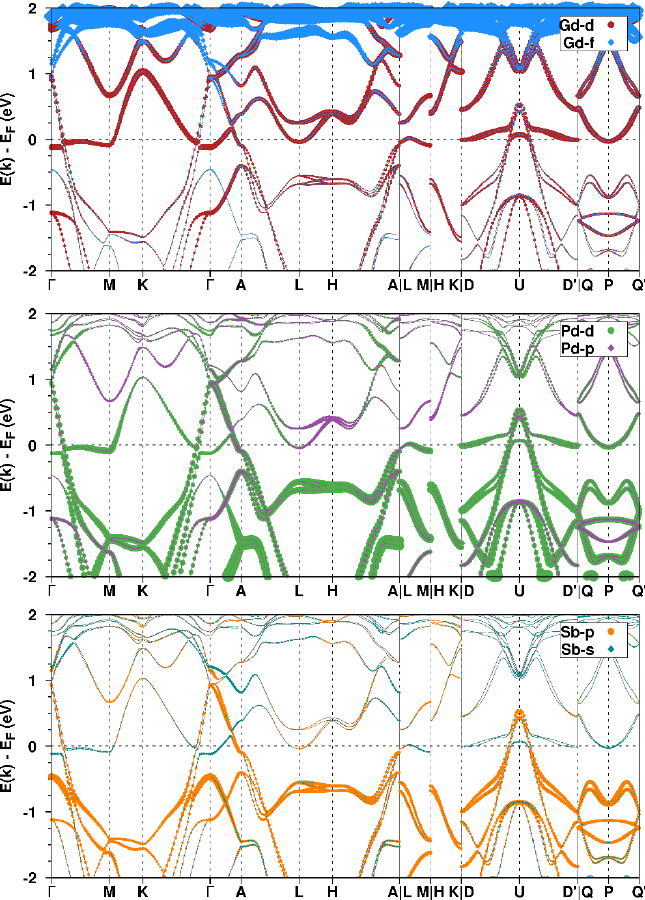}
\caption{(Color online) Atomic orbital projected electronic structure in presence of SOC. } 
\label{fig:fatband}
\end{figure}

{\color{black}
To gain insight into the orbital character of the spin-split bands, we performed an orbital-projected band-structure analysis, as reported in Fig. \ref{fig:fatband}. Along the spin-split directions D-U-D$'$ and Q-P-Q$'$, the valence bands exhibit predominantly hybridized Pd-4$d$ and Sb-5$p$ character, while the conduction bands also display an appreciable contribution from Gd-5$d$ states. Interestingly, although the magnetic moments are primarily associated with the localized Gd-4$f$ electrons, the altermagnetic spin splitting manifests itself in bands with substantial itinerant orbital character, including states associated with the nominally nonmagnetic Pd and Sb atoms. This indicates that the exchange polarization associated with the localized Gd moments extends to the itinerant electronic states. However, the orbital-projected band structure alone does not allow us to identify the microscopic exchange mechanism responsible for the antiferromagnetic ordering of the Gd moments, nor to establish the relative importance of the different orbital channels in determining the magnitude of the altermagnetic spin splitting.
}


\begin{figure*}[ht!]
\centering
\includegraphics[width=0.95\linewidth]{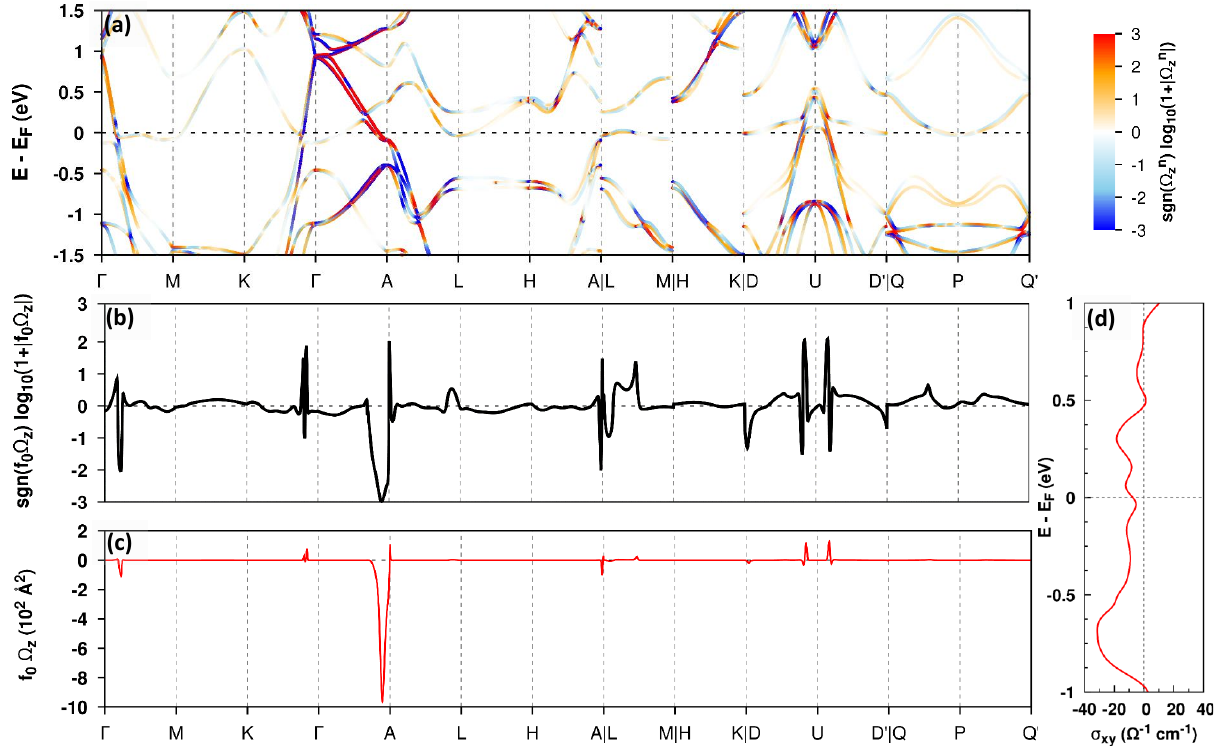}
\caption{
Berry curvature and anomalous Hall conductivity of A-type antiferromagnetic GdPdSb. (a) Berry-curvature fatband along selected high-symmetry paths. The color scale represents $\mathrm{sgn}(\Omega_z^n)\log_{10}(1+|\Omega_z^n|)$ with $n$ being the band-index. (b) Signed-log plot of the occupied Berry-curvature density $f_0\Omega_z$ along the same path at Fermi level (E$_F$). (c) Linear-scale plot of $f_0\Omega_z$, highlighting sharp local Berry-curvature hotspots at E$_F$. (d) chemical potential dependence of the symmetry-allowed anomalous Hall conductivity $\sigma_{xy}^{\mathrm{AHC}}$. The Berry-curvature plots in (a)--(c) are local high-symmetry-path diagnostics, whereas $\sigma_{xy}^{\mathrm{AHC}}$ in (d) is obtained from the full Brillouin-zone integral. The small value of AHC near $E_F$ indicates strong cancellation of Berry-curvature contributions over the full BZ.
}
\label{fig:AHC}
\end{figure*}

\subsection{Anomalous and spin anomalous Hall responses}
\label{sec:hall_response}

Having established the altermagnetic spin splitting and the associated relativistic electronic structure, we now discuss the Berry curvature driven Hall responses of A-type antiferromagnetic GdPdSb. We first analyze the charge anomalous Hall conductivity (AHC), which is governed by the ordinary Berry
curvature, and then discuss the spin anomalous Hall conductivity (SHC), which is governed by the spin Berry curvature.

\subsubsection{Anomalous Hall conductivity}
\label{sec:AHC}

The intrinsic anomalous Hall conductivity is evaluated from the Berry curvature as \cite{BC2010RMP,Colloquium2023,AHE2010}
\begin{equation}
\sigma_{ij}^{\mathrm{AHC}}(\mu) =-\frac{e^2}{\hbar}
\sum_n \int_{\mathrm{BZ}} \frac{d^3k}{(2\pi)^3} f_0\!\left(\varepsilon_{n\bk}-\mu\right) \Omega_{ij}^{n}(\bk),
\label{eq:ahc}
\end{equation}
where $f_0$, $\varepsilon_{n\bk}$, $\mu$ are the Fermi--Dirac distribution function, dispersion, and chemical potential, respectively and
\begin{equation}
\Omega_{ij}^{n}(\bk)
=
-2\,\mathrm{Im}
\sum_{m\neq n}
\frac{
\langle u_{n\bk}|\partial_{k_i}H|u_{m\bk}\rangle
\langle u_{m\bk}|\partial_{k_j}H|u_{n\bk}\rangle
}{
\left(\varepsilon_{n\bk}-\varepsilon_{m\bk}\right)^2
}.
\label{eq:berry_curvature}
\end{equation}
The Berry curvature ($\Omega_{ij}^{n}$) is reported in units of $\mathrm{\AA}^2$, while the AHC is reported in units of $\Omega^{-1}\,\mathrm{cm}^{-1}$. For the $P2_1/m.1$(11.50) MSG, the only symmetry-allowed anomalous Hall component is $\sigma_{xy}^{\mathrm{AHC}}$ \cite{Seemann2015Symmetry}. Equivalently, the relevant Berry-curvature component is $\Omega_z\equiv\Omega_{xy}$, and
\begin{equation}
\sigma_{xy}^{\mathrm{AHC}}(\mu)
=
-\frac{e^2}{\hbar}
\sum_n
\int_{\mathrm{BZ}}
\frac{d^3k}{(2\pi)^3}
f_0\!\left(\varepsilon_{n\bk}-\mu\right)
\Omega_z^{n}(\bk).
\label{eq:sigma_xy_ahc}
\end{equation}

Figure~\ref{fig:AHC} shows the calculated Berry curvature and the corresponding AHC. The Berry-curvature fatband displays the local band-resolved $\Omega_z^n(\bk)$ along selected high-symmetry paths. We also show the occupied Berry-curvature density along the same path, defined
as
\begin{equation}
f_0\Omega_z(\bk)
=
\sum_n
f_0\!\left(\varepsilon_{n\bk}-E_F\right)
\Omega_z^n(\bk).
\label{eq:berry_density_ahc}
\end{equation}
These path-resolved quantities identify local Berry-curvature hotspots, but they should not be interpreted as the full anomalous Hall conductivity. The AHC is obtained only after integration over the full three-dimensional Brillouin zone.

Although sharp Berry-curvature hotspots appear near the Fermi level along some high-symmetry directions, the net AHC remains small. This indicates substantial cancellation between positive and negative Berry-curvature contributions after integration over the full Brillouin zone. Therefore, the high-symmetry-path Berry-curvature plots reveal local sources of Berry curvature, while the small integrated $\sigma_{xy}^{\mathrm{AHC}}$ reflects the global phase-space cancellation of these contributions.

\subsubsection{Spin anomalous Hall conductivity}
\label{sec:spinHall}

We next discuss the intrinsic spin Hall current response. The spin anomalous Hall conductivity is evaluated from the spin Berry curvature as \cite{SHE2015,SpinHall2008PRL}
\begin{equation}
\sigma_{ij}^{s_\alpha}(\mu)
=
\frac{e}{\hbar}
\sum_n
\int_{\mathrm{BZ}}
\frac{d^3k}{(2\pi)^3}
f_0\!\left(\varepsilon_{n\bk}-\mu\right)
\Omega_{ij,n}^{s_\alpha}(\bk),
\label{eq:spinSigma}
\end{equation}
where $i$ denotes the spin-current direction, $j$ denotes the direction of the applied electric field, and $\alpha=x,y,z$ labels the spin polarization. For brevity, we henceforth use the notation $\sigma_{ij}^{\alpha}$ to denote $\sigma_{ij}^{s_\alpha}$. The spin Berry curvature is evaluated from the Kubo formula \cite{SHE2015,SpinHall2008PRL}
\begin{equation}
\Omega_{ij,n}^{s_\alpha}(\bk)
=
-2\,\mathrm{Im}
\sum_{m\neq n}
\frac{
\langle u_{n\bk}|
\hat{J}_{i}^{s_\alpha}
|u_{m\bk}\rangle
\langle u_{m\bk}|
\hat{v}_{j}
|u_{n\bk}\rangle
}{
\left(\varepsilon_{n\bk}-\varepsilon_{m\bk}\right)^2
},
\label{eq:spinBC}
\end{equation}
with the spin-current operator
\begin{equation}
\hat{J}_{i}^{s_\alpha}
=
\frac{1}{2}
\left\{
\hat{s}_{\alpha},
\hat{v}_{i}
\right\},
\qquad
\hat{s}_{\alpha}
=
\frac{\hbar}{2}\hat{\sigma}_{\alpha}.
\label{eq:spinCurrent}
\end{equation}
Here $\hat{v}_{i}$ is the velocity operator and $\hat{\sigma}_{\alpha}$ is the Pauli matrix. The SHC is reported in the conventional unit $(\hbar/e)\,\Omega^{-1}\,\mathrm{cm}^{-1}$.

\begin{figure}[t]
\centering
\includegraphics[width=\linewidth]{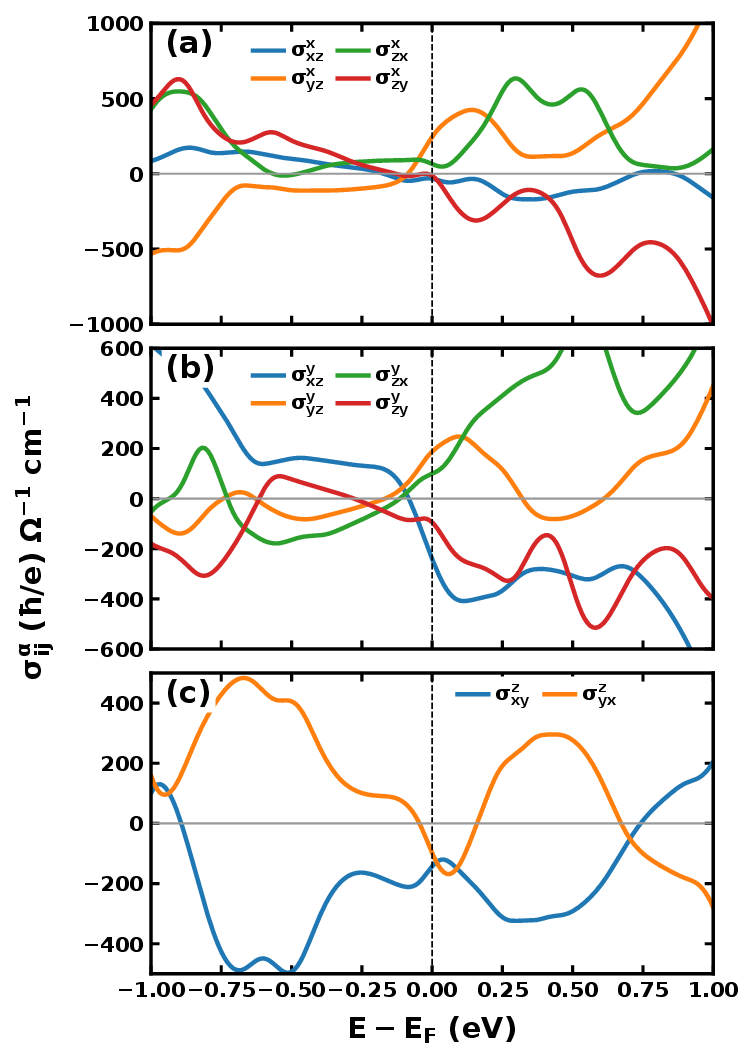}
\caption{Spin Berry curvature driven spin anomalous Hall conductivity of A-type antiferromagnetic
GdPdSb. Chemical potential dependence of the symmetry-allowed SHC components for (a) $x$-, (b) $y$-, and (c) $z$-spin polarization. The
vertical dashed line marks the Fermi level.}
\label{fig:SHC}
\end{figure}

Following the symmetry classification of linear-response tensors
\cite{Seemann2015Symmetry}, the allowed spin Hall conductivity components
are strongly constrained by the magnetic symmetry. For the chosen in-plane
N\'eel-vector orientation, with the Gd moments along $[1\bar{1}00]$, the
SOC-coupled A-type antiferromagnetic state is described by the monoclinic
magnetic space group $P2_1/m.1$ in BNS notation
(No.~11.50)~\cite{Stokes:zm5027}. We focus here on the spin Hall response, in which the
spin current flows perpendicular to the applied electric field. The
symmetry-allowed Hall components considered here are $\sigma^x_{xz}$, $\sigma^x_{yz}$, $\sigma^x_{zx}$, $\sigma^x_{zy}$,
$\sigma^y_{xz}$, $\sigma^y_{yz}$, $\sigma^y_{zx}$, $\sigma^y_{zy}$,
$\sigma^z_{xy}$, and $\sigma^z_{yx}$. Figure~\ref{fig:SHC} shows the chemical potential dependence of the symmetry-allowed SHC components calculated on a dense $k$-mesh at $k_{\rm B}T=26$~meV. The response is strongly energy dependent, reflecting the sensitivity of the spin Berry
curvature to SOC-induced avoided crossings and near-degenerate bands. The different spin-polarized Hall components dominate in different
chemical potential regions, showing that the intrinsic spin-current response is controlled by the detailed interband structure near the Fermi
level.

The finite $z$-spin-polarized Hall response should not be interpreted solely in terms of the diagonal band spin expectation value
$\langle S_z\rangle$. Although $\langle S_z\rangle$ is comparatively small along the spin-split bands, transverse components such
as $\sigma^z_{xy}$ and $\sigma^z_{yx}$ are symmetry-allowed and remain finite. This is because the intrinsic SHC is governed by interband matrix elements of the spin-current and velocity operators, as shown in Eqs.~\eqref{eq:spinSigma} and \eqref{eq:spinBC}, rather than by the
diagonal spin expectation value alone.

\begin{figure}[ht!]
\centering
\includegraphics[width=\linewidth]{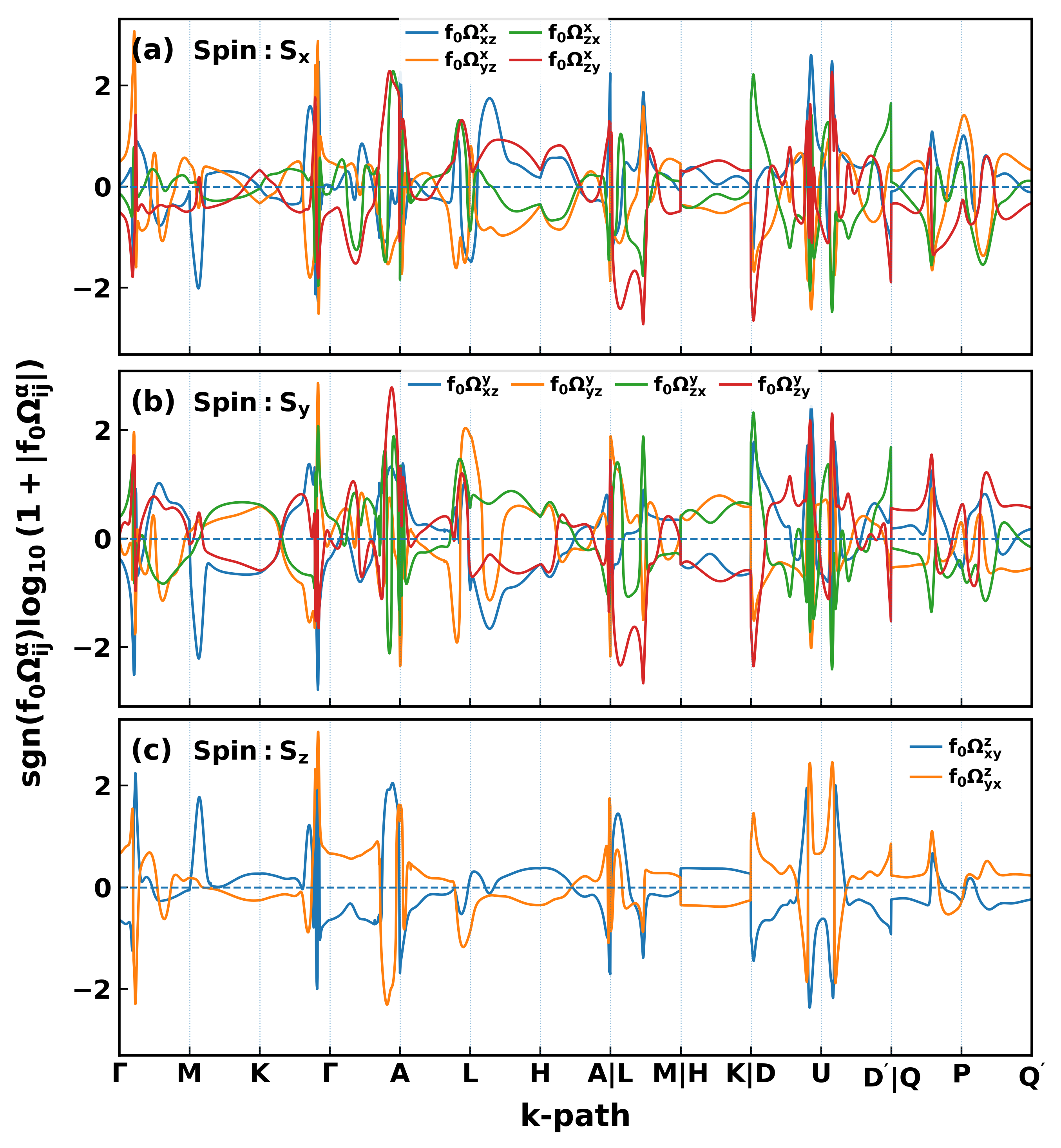}
\caption{
Path-resolved spin Berry-curvature density of A-type antiferromagnetic GdPdSb at the Fermi level (E$_F$). Representative
symmetry-allowed components of $f_0\Omega_{ij}^{\alpha}(\bk)$ are shown along the same high-symmetry path
used for the band-structure analysis. Panels (a), (b), and (c) correspond to $x$-, $y$-, and $z$-spin polarization, respectively. The plotted
quantity is $\mathrm{sgn}(f_0\Omega_{ij}^\alpha)\log_{10}(1+|f_0\Omega_{ij}^\alpha|)$, which highlights both positive and negative spin Berry-curvature hotspots. These path-resolved quantities identify local sources of spin Berry curvature, whereas the SHCs in Fig.~\ref{fig:SHC} are obtained from the full Brillouin-zone integration.
}
\label{fig:sbc_kpath}
\end{figure}

The coexistence of robust altermagnetic spin splitting and finite SHC provides a natural microscopic interpretation of the spin-transport
response. The altermagnetic exchange field generates momentum-dependent spin-split bands already in the absence of SOC, while SOC entangles spin and orbital degrees of freedom and produces finite spin Berry curvature. Consequently, GdPdSb realizes a transverse spin-current response that is rooted in the altermagnetic band structure in the presence of spin--orbit coupling.

We also evaluate the path-resolved spin Berry-curvature density at the Fermi level. Figure~\ref{fig:sbc_kpath} shows representative
symmetry allowed components of $f_0\Omega_{ij}^{\alpha}(\bk)$ along the same momentum path used for the band-structure analysis, where
\begin{equation}
f_0\Omega_{ij}^{\alpha}(\bk)
=
\sum_n
f_0\!\left(\varepsilon_{n\bk}-E_F\right)
\Omega_{ij,n}^{s_\alpha}(\bk).
\label{eq:spinBCdensity}
\end{equation}
The spin Berry curvature exhibits pronounced positive and negative peaks near SOC-induced avoided crossings and near-degenerate spin-split bands. Strong peaks also appear along the off-high-symmetry segments, where the altermagnetic spin splitting is clearly
visible. The large peaks arise from band pairs that are close in energy near the Fermi level. In these regions, the small energy denominator
$(\varepsilon_{n\bk}-\varepsilon_{m\bk})^2$ in Eq.~\eqref{eq:spinBC} amplifies the interband contribution, provided that the spin-current and
velocity matrix elements are nonzero. Since the plotted quantity is a high-symmetry-path diagnostic, the magnitude of individual peaks should
not be interpreted as the full SHC, which is obtained only after integration over the full Brillouin zone.

\begin{table}[t]
\centering
\caption{
{\color{black}Calculated local spin magnetic moment of Gd and
symmetry-allowed components of the intrinsic anomalous
Hall conductivity (AHC) and transverse spin Hall
conductivity (SHC) of A-type antiferromagnetic GdPdSb
[MSG $P2_1/m.1$ (No.~11.50)].
The conductivities are evaluated at the Fermi level
with $k_{\rm B}T=26$ meV.
}}
\label{tab:magnetic_transport}
\renewcommand{\arraystretch}{1.15}
\begin{ruledtabular}
\begin{tabular}{lcr}
Quantity & Component & Value \\
\hline

\multicolumn{3}{c}{
\textit{Local spin magnetic moment}
($\mu_{\rm B}$/Gd)} \\[3pt]

Gd & $|\mathbf{m}_{\rm Gd}|$ & 6.86 \\[3pt]

\hline

\multicolumn{3}{c}{
\textit{AHC} ($\Omega^{-1}\mathrm{cm}^{-1}$)} \\[3pt]

 & $\sigma_{xy}^{\rm AHC}$ & $-2.80$ \\[3pt]

\hline

\multicolumn{3}{c}{
\textit{SHC} ($(\hbar/e)\Omega^{-1}\mathrm{cm}^{-1}$)}
\\[4pt]

$x$-spin polarization
 & $\sigma_{xz}^{x}$ & $-33.18$ \\
 & $\sigma_{yz}^{x}$ & $249.54$ \\
 & $\sigma_{zx}^{x}$ & $63.84$  \\
 & $\sigma_{zy}^{x}$ & $-15.39$ \\[5pt]

$y$-spin polarization
 & $\sigma_{xz}^{y}$ & $-245.20$ \\
 & $\sigma_{yz}^{y}$ & $189.57$  \\
 & $\sigma_{zx}^{y}$ & $100.16$  \\
 & $\sigma_{zy}^{y}$ & $-96.29$  \\[5pt]

$z$-spin polarization
 & $\sigma_{xy}^{z}$ & $-140.67$ \\
 & $\sigma_{yx}^{z}$ & $-101.63$ \\[2pt]

\end{tabular}
\end{ruledtabular}
\end{table}

{\color{black}For completeness, Table \ref{tab:magnetic_transport} summarizes the calculated local spin magnetic moment of Gd and the symmetry-allowed components of the intrinsic AHC and SHC at the Fermi level. The two oppositely aligned Gd sublattices exhibit nearly identical local spin magnetic moments of approximately $6.86\,\mu_{\rm B}$ per Gd atom. While the AHC remains very small at the Fermi level ($-2.80\,\Omega^{-1}\mathrm{cm}^{-1}$), several SHC components exhibit appreciable magnitudes, particularly $\sigma_{yz}^{x}$ and $\sigma_{xz}^{y}$, reaching $249.54$ and $-245.20\,(\hbar/e)\Omega^{-1}\mathrm{cm}^{-1}$, respectively. The tabulated results complement the chemical potential dependent conductivities presented in Figs. \ref{fig:AHC} and \ref{fig:SHC} and facilitate quantitative comparison with other altermagnetic materials.}

\section{Conclusion}
\label{sec:conclusion}

We have shown that A-type antiferromagnetic GdPdSb satisfies the symmetry requirements for altermagnetic spin splitting. In the absence of spin--orbit coupling, the opposite-spin sublattices are related by combined spin and spatial operations involving mirror and rotational symmetries. These symmetries protect spin degeneracies on selected high-symmetry lines and planes, while allowing momentum-dependent spin splitting away from them. First-principles calculations confirm this characteristic altermagnetic band structure.
Upon inclusion of spin--orbit coupling, the system is described by the MSG $P2_1/m.1$ (11.50). The altermagnetic splitting largely persists in the relativistic band structure, indicating that the dominant spin splitting has a nonrelativistic altermagnetic origin rather than an SOC origin. Spin--orbit coupling mainly introduces avoided crossings, spin mixing, and finite Berry curvatures. The calculated spin expectation value shows that the split bands are predominantly polarized in-plane, consistent with the direction of the ordered Gd moments.
We further analyzed the intrinsic anomalous Hall and spin anomalous Hall responses of the relativistic antiferromagnetic phase. The magnetic symmetry allows a finite anomalous Hall conductivity $\sigma_{xy}^{\mathrm{AHC}}$; however, its magnitude remains small near the Fermi level due to cancellation between positive and negative Berry-curvature contributions over the full Brillouin zone. In contrast, several spin anomalous Hall conductivity components are symmetry allowed and remain finite. In particular, finite $z$-spin-polarized Hall responses such as $\sigma^z_{xy}$ and $\sigma^z_{yx}$ occur even though the band-resolved $\langle S_z\rangle$ is comparatively small near the Fermi level. This highlights the interband nature of the intrinsic spin-current response, which is governed by spin-current matrix elements and spin Berry curvature rather than by the diagonal spin expectation value alone. In other terms, spin-splitting values are mainly determined by the static interaction of the electron spins with the Gd planar magnetic moments, while the spin anomalous Hall currents result from the dynamical correlation of electron spin and velocities.

Because the spin-splitting criterion follows from the symmetry algebra of the magnetic prototype, rather than from an accidental material-specific band feature, the same analysis provides a useful design principle for related ternary rare-earth compounds. In particular, compounds crystallizing in the same hexagonal $P6_3/mmc$-derived structural prototype and realizing the same A-type antiferromagnetic arrangement of rare-earth moments are natural candidates for altermagnetic spin splitting. The magnitude of the splitting and the associated Hall responses, however, will depend on the specific rare-earth ion, lattice parameters, spin--orbit coupling strength, and  electronic band topology.

Overall, GdPdSb provides a rare-earth altermagnetic platform in which nonrelativistic altermagnetic spin splitting coexists with relativistic charge anomalous Hall and spin anomalous Hall current responses. The coexistence of compensated magnetic order, momentum-dependent spin splitting, and symmetry allowed spin Hall current generation makes GdPdSb a promising candidate for compensated spintronic applications.

\section{Acknowledgment}
We acknowledge support from the Italian Ministry of University and Research (MUR), financed by the European Union – Next Generation EU, through the PRIN 2022 project SUBLI ``Sustainable spin generators based on Van der Waals dichalcogenides,'' contract No. 2022M3WXE7 and from the PRIN 2022 project TOTEM ``Engineering topological quantum phases in hexagonal ternary compounds'' contract No. 2022HTPC2B. CKB thanks Bishal Das for helpful discussions. 

\appendix
\section{Computational details}
\label{sec:computational_details}

First-principles calculations were performed within density functional theory (DFT)~\cite{Hohenberg1964,Kohn1965} using the projector
augmented wave method as implemented in the Vienna \textit{ab-initio} Simulation Package  VASP)~\cite{kresse1996abinitio,kresse1996efficiency,kresse1996Efficient}. The exchange-correlation functional was treated within the
generalized gradient approximation of Perdew, Burke, and Ernzerhof (PBE)~\cite{PBE1996Functional}. For the relativistic calculations,
spin--orbit coupling was included self consistently. 
The Brillouin-zone integration for the self-consistent DFT calculations was performed using a $12\times12\times6$ $\Gamma$-centered $\mathbf{k}$ mesh and the tetrahedron method. The total energy convergence criterion was set to $10^{-6}$~eV, and a plane-wave energy cutoff of 500~eV was used for all calculations. The calculations were performed using the experimental hexagonal lattice parameters $a=4.565~\mathrm{\AA}$ and $c=7.443~\mathrm{\AA}$ reported for GdPdSb in the RPdSb series~\cite{malik1991magnetic}.

Correlation effects associated with the localized Gd-$4f$ states were treated within the DFT+$U$ approach using the rotationally invariant Dudarev method~\cite{Dudarev1998}. An effective Hubbard parameter $U_{\mathrm{eff}}=4.7$~eV was applied to the Gd-$4f$ orbitals. This value was obtained self-consistently using Quantum ESPRESSO \cite{Giannozzi_2009,Giannozzi_2017, Timrov2021HubbardU}. 
A tight-binding Wannier Hamiltonian was constructed from the converged DFT results using \textsc{Wannier90}~\cite{w901,w902,w903,w904,w905,w906}. The Wannier basis was generated using atomic-like projections onto Gd$(d,f)$, Pd$(d)$, and Sb$(s,p)$ orbitals. The resulting Wannier interpolated Hamiltonian was used to evaluate the Berry curvature, spin Berry curvature, anomalous Hall conductivity, and spin anomalous Hall conductivity.
The Hall conductivities were evaluated by dense Brillouin-zone integration. Unless otherwise stated, both the anomalous Hall conductivity and the spin anomalous Hall conductivity were computed on a $500\times500\times400$ $\mathbf{k}$ grid with a Fermi--Dirac broadening of $k_{\rm B}T=0.026$~eV. 
To ensure numerical reliability, convergence of the Hall conductivities was tested by repeating the Brillouin-zone integration for several dense $\mathbf{k}$ meshes. The symmetry allowed tensor components, the sign of the response, and the main features of the chemical potential dependence were found to be stable with respect to further refinement of the $\mathbf{k}$ grid. The high symmetry path Berry curvature and spin Berry curvature plots were used only as local diagnostics of the dominant interband contributions, whereas the conductivities reported in the manuscript were obtained from full three-dimensional Brillouin zone integrations.

\bibliography{ref}
\end{document}